\documentclass[11pt]{article}
\usepackage[margin=2.5cm]{geometry}
\usepackage[T1]{fontenc}
\usepackage{lmodern}
\usepackage{amsmath}
\usepackage{booktabs}
\usepackage{tabularx}
\usepackage[numbers,sort&compress]{natbib}
\usepackage[hidelinks]{hyperref}
\usepackage{url}

\title{Illusion-image-index: an index of 47,000 visual-illusion images from the web,
with model labels checked by a blind human rater}
\author{Eiji Watanabe\\
\small Laboratory of Neurophysiology, National Institute for Basic Biology, Okazaki, Japan\\
\small \texttt{eijwat@gmail.com} \quad ORCID 0000-0001-9089-8122}
\date{}

\begin{document}
\maketitle

\begin{abstract}
Images of visual illusions are spread over scientists' pages, illusion blogs, Wikimedia Commons and photo sites.
Most of them cannot be redistributed, and existing illusion datasets for machine learning hold a few hundred
curated items. We collected 47,413 distinct pictures (55,468 files, 60,362 source records) from 29 sources in
October 2026 and built an index of them. Each picture was labelled from the image alone by a vision-language model
(Claude Opus 5.5), without its source or title, as a visual illusion (15,304), trick art (5,738), not an illusion
(24,582) or unsure (1,789). The illusions that are not small and not a variant of another work (11,421) were
assigned perceptual categories, such as geometric, lightness, colour, motion, depth or ambiguous figures. A blind
human check of 300 pictures agreed with the final labels on 67\% (Cohen's $\kappa = 0.52$), and on 83\% for illusion
versus the rest. In a check of 351 categorised pictures, the human categories contained the model's main category
for impossible figures (87\%) and motion (80\%) most often, and for afterimages (27\%) and depth (13\%) least often.
The index gives, for every picture, the source pages, authors, dates, stated licences, perceptual hashes, groupings of
variants of the same work and links to 353 Wikidata illusion concepts. Images are bundled only when their licence
allows redistribution and they passed a screen for reposts of other people's work, which included a visual check:
2,529 files (2,449 pictures). All other images are given as links to the pages where they are published. The tables,
the crawler and the screening code are released under open licences.
\end{abstract}

\section{Introduction}

Visual illusions show where perception departs from the physical stimulus, and they have long been used to probe
the assumptions of the visual system \citep{gregory1997}. They are now also used to probe artificial systems: deep
networks trained for prediction reproduce illusory motion \citep{watanabe2018}, convolutional networks are deceived by
lightness and colour illusions \citep{gomezvilla2019}, and vision-language models (VLMs) are tested on illusion
images directly \citep{zhang2023grounding,shahgir2024illusionvqa,guan2024hallusionbench,ullman2024illusion,
watanabe2026ladder}.

The illusion images that exist, however, are hard to find in one place. Thousands of them are published on the
pages of researchers and artists \citep{kitaokaweb,bachweb}, on curated sites such as The Illusions Index
\citep{illusionsindex}, on blogs that repost them, and on Wikimedia Commons and Flickr. The same figure appears in
many sizes, colours and crops, often without its author. Most images may not be redistributed. Datasets built for
machine learning are therefore small and curated: the comprehension task of IllusionVQA uses 374 images
\citep{shahgir2024illusionvqa}, and HallusionBench, which covers illusions among other topics, has 346 images in all
\citep{guan2024hallusionbench}.

Here we describe an \emph{index} rather than a dataset of images. It lists every picture we collected, says what it
is and where it is published, and bundles the image only where the licence allows. We describe
\begin{enumerate}
\item how the images were collected and grouped (Section~\ref{sec:collection});
\item how each picture was labelled and categorised by a model from the image alone, and how far a blind human
      rater agreed (Sections~\ref{sec:labels} and~\ref{sec:categories});
\item how licences were handled and how possible reposts were screened out of the image release
      (Section~\ref{sec:licences});
\item the tables and their limits (Sections~\ref{sec:tables} and~\ref{sec:limits}).
\end{enumerate}

\section{Collection}\label{sec:collection}

\subsection{Sources}

The sources were chosen as sites that collect illusion images, plus Wikimedia Commons and Wikipedia. We did not
widen the scope beyond that list during collection. Table~\ref{tab:sources} lists the sources with records. The
largest are
\begin{itemize}
\item Akiyoshi Kitaoka's pages \citep{kitaokaweb}, which hold his own illusion works;
\item Flickr images under Creative Commons licences, found through the Openverse search service with
      illusion-related queries;
\item the blog Mighty Optical Illusions;
\item the \emph{Optical illusions} category tree of Wikimedia Commons, three levels deep, with categories that are
      not about illusions (logos, colour theory, photography techniques and the like) excluded by a hand-made list.
\end{itemize}
Smaller sources are laboratory pages, illusion contests, the Visiome Platform (where authors deposit illusions under
Creative Commons licences), the Journal of Illusion, Luckiesh's book of 1922 \citep{luckiesh1922} from Project
Gutenberg, and the images of the IllusionVQA dataset \citep{shahgir2024illusionvqa}. ViperLib, which is now offline,
was read from the Internet Archive.

\begin{table}[t]
\centering
\small
\caption{Sources. \emph{Records}: listings of a file by the source. \emph{Pictures}: distinct pictures among them (a
picture can come from several sources). The four right columns give the final labels of those pictures.}
\label{tab:sources}
\begin{tabular}{lrrrrrr}
\toprule
source & records & pictures & illusion & trick & not & unsure \\
\midrule
Kitaoka's pages & 21,208 & 15,544 & 9,913 & 171 & 4,756 & 703 \\
Flickr via Openverse & 12,258 & 12,042 & 504 & 599 & 10,796 & 143 \\
Mighty Optical Illusions & 9,072 & 5,714 & 972 & 2,031 & 2,602 & 109 \\
Wikimedia Commons & 7,261 & 7,045 & 1,021 & 2,180 & 3,620 & 224 \\
Illusionen.org & 1,783 & 1,716 & 454 & 683 & 552 & 27 \\
Visiome Platform & 1,268 & 233 & 195 & 1 & 17 & 19 \\
ViperLib (Internet Archive) & 1,133 & 1,097 & 641 & 8 & 198 & 250 \\
Kodaka Lab & 1,092 & 910 & 39 & 21 & 817 & 33 \\
OpticalIllusion.net & 852 & 513 & 197 & 18 & 226 & 72 \\
Archimedes Lab & 613 & 464 & 87 & 14 & 352 & 11 \\
Sugihara's pages & 601 & 530 & 332 & 9 & 155 & 34 \\
IllusionVQA images & 450 & 370 & 165 & 108 & 86 & 11 \\
Best Illusion of the Year & 355 & 281 & 118 & 5 & 132 & 26 \\
Anstis Lab & 338 & 202 & 94 & 1 & 80 & 27 \\
Science Museum of Visual Illusions (Arai) & 287 & 237 & 153 & 1 & 73 & 10 \\
Journal of Illusion & 265 & 226 & 179 & 3 & 29 & 15 \\
Illusion contest (sakkon) & 256 & 219 & 159 & 2 & 32 & 26 \\
NTT Illusion Forum & 239 & 204 & 170 & 2 & 10 & 22 \\
The Illusions Index & 174 & 161 & 103 & 18 & 31 & 9 \\
Michael Bach's pages & 172 & 125 & 84 & 8 & 21 & 11 \\
Novick's pages & 159 & 140 & 138 & 0 & 2 & 0 \\
Panoptikum & 148 & 134 & 36 & 22 & 71 & 5 \\
EyeTricks & 104 & 103 & 47 & 31 & 20 & 5 \\
Project Gutenberg (Luckiesh) & 102 & 102 & 63 & 7 & 19 & 13 \\
IllusionWorks & 66 & 66 & 21 & 3 & 34 & 8 \\
benricho & 52 & 52 & 44 & 0 & 5 & 3 \\
Shapiro's pages & 36 & 29 & 18 & 0 & 11 & 0 \\
i-zukan & 9 & 9 & 9 & 0 & 0 & 0 \\
Wikidebrouillard & 9 & 9 & 5 & 0 & 3 & 1 \\
\midrule
all & 60,362 & 47,413 & 15,304 & 5,738 & 24,582 & 1,789 \\
\bottomrule
\end{tabular}
\end{table}

\subsection{Crawler}

The crawler is a Python program that uses only the \texttt{requests} and \texttt{Pillow} packages. It follows
\texttt{robots.txt} and the sites' terms, keeps at least one second between requests to the same host, names itself
and a contact address in the User-Agent, and does not pass logins, paywalls or other access controls. Still images
and animated GIFs were collected; videos were not. For each file it records the page URL, file URL, retrieval time,
title, author, credit line, date and the licence as stated by the source. Where a source states no licence, the
licence is recorded as unknown, not guessed. The collection ran from 2 to 6 October 2026 and stored 60,362 records.
Files are stored unchanged, identified by their SHA-256, on two mirrored disks.

Michael Bach's site gives the content signal \texttt{search=yes, ai-input=no, ai-train=yes} in its
\texttt{robots.txt}. Its 172 records (124 pictures) carry the flag \texttt{no\_ai\_input}. These pictures were
labelled and categorised by the model like all the others (Sections~\ref{sec:labels} and~\ref{sec:categories}); their
images are not distributed. Users of these pictures should follow the signal of the site.

\subsection{Pictures and works}

Files that are the same image at different sizes or formats were grouped into a \emph{picture} by perceptual hashes
(64-bit dHash and aHash) and size ratios; a picture is identified by the SHA-256 of its largest file. The 55,468
distinct files form 47,413 pictures, 978 of which come from more than one source. Of the files, 43,356 are JPEG,
7,024 PNG, 4,543 GIF (3,207 animated), 441 SVG and the rest TIFF or WebP; together they take 55~GB.

Many illusions are published as series: the same pattern in several colours, a crop of a larger panel, or a figure
with an added label. These were grouped into \emph{works}. Sheets of thumbnails from the same page were shown to model
sub-agents (Claude Opus 5.5), which marked tiles that are versions of the same work (another colour, crop, frame,
small edit, or a panel containing it), but kept apart different drawings of the same kind of illusion; when unsure,
they were told not to group. A representative was chosen for each work (the picture on the most pages and files,
then the largest). The 1,062 works with more than one picture contain 3,321 pictures, so that 2,259 pictures are
non-representative variants; most of them (2,001) are colour variants in Kitaoka's series.

\section{Labels}\label{sec:labels}

\subsection{Definitions}

We define a visual illusion as a picture whose answer lies in the eye or brain: what is perceived differs from what
is physically there, and the effect persists after the observer knows the answer. Trick art is kept apart: its
answer is plain once seen, and the effect comes from how the picture was made. Four labels are used:
\begin{description}
\item[illusion] e.g.\ lines that look bent or tilted, equal sizes or greys that look different, a still image that
  seems to move, afterimages, fading, illusory contours, impossible figures, face-processing illusions such as the
  Thatcher illusion, and stimuli or diagrams that demonstrate such an effect. Ambiguous figures that keep flipping
  after both readings are known (Necker cube, Schr\"oder stairs, Rubin's vase, the duck--rabbit) and hybrid images
  that change with viewing distance are included.
\item[trick] trompe-l'\oe il, 3-D street art, anamorphic paintings, forced-perspective photographs; pareidolia
  (faces in rocks, objects or clouds); double images (many small things forming a face or skull); hidden pictures
  and camouflage.
\item[not\_illusion] anything else: ordinary photographs, art, logos, text, book covers, products, physical
  optical phenomena such as mirages or reflections.
\item[unsure] the judge cannot tell, e.g.\ because the picture is too small or needs context.
\end{description}
The line between illusion and trick art for pareidolia, double images and hidden pictures was set after the first
human check (below).

\subsection{Procedure}

Labels were given by sub-agents of Claude Opus 5.5 that had no context other than the instructions and the image.
Pictures were rendered as numbered tiles on contact sheets; an animation was shown as four of its frames. The
sub-agents saw neither the source, the title, the file name nor any human judgement, and they wrote a label and a
note of a few words (``what it is'') for each tile. Two rounds were run:
\begin{enumerate}
\item a pilot of 1,000 pictures and then the other 46,410 pictures, on sheets of 12 tiles (847 pictures keep their
      pilot label), with trick art given as \texttt{not\_illusion} plus a trick flag (model \texttt{blind-v2});
\item after the human check, 6,608 pictures were judged again on sheets of six larger tiles, with the definitions
      above (model \texttt{blind-v3}): all pictures labelled unsure and all illusions whose note mentioned faces,
      double images, hidden pictures or the like.
\end{enumerate}
The latest label of each picture is the final label. The table \texttt{pictures.csv} gives the label, the round that
gave it and the note.

\subsection{Blind human check}

Before the second round, the author labelled 300 pictures without seeing the model's label, the source or the title,
on a screen without a default answer. The 300 were drawn at random, 100 from each first-round label (illusion,
not an illusion, unsure), so the sample over-represents the hard cases and is not a random sample of the index.
They were not redrawn afterwards.

Table~\ref{tab:check} compares the final labels with the human labels. The four labels agree on 201 of 300 (67\%;
$\kappa = 0.52$). Before the second round the agreement was 170 of 300 (57\%; $\kappa = 0.39$, reading the trick
flag as a label). The change came almost all from the 100 pictures the first round had called unsure (agreement 16
before, 42 after); for the other two strata it was 81 to 86 and 73 to 73. Illusion versus the
rest agrees on 83\%. Of the 122 pictures with the final label illusion, the rater also called 102 (84\%) an
illusion; of the 132 the rater called an illusion, the final label was illusion for 102 (77\%), and 19 were still
unsure.

\begin{table}[t]
\centering
\small
\caption{Final labels against the blind human labels for 300 pictures (rows: final label; columns: human).}
\label{tab:check}
\begin{tabular}{lrrrrr}
\toprule
 & illusion & trick & not\_illusion & unsure & total \\
\midrule
illusion & 102 & 1 & 11 & 8 & 122 \\
trick & 2 & 24 & 8 & 3 & 37 \\
not\_illusion & 9 & 9 & 67 & 13 & 98 \\
unsure & 19 & 1 & 15 & 8 & 43 \\
\midrule
total & 132 & 35 & 101 & 32 & 300 \\
\bottomrule
\end{tabular}
\end{table}

\subsection{Label counts}

The final labels are illusion 15,304, trick 5,738, not an illusion 24,582 and unsure 1,789. Most not-illusion pictures
come from Flickr and Commons, where the illusion queries and categories also return ordinary photographs; most trick
art comes from Commons, Mighty Optical Illusions and Illusionen.org (Table~\ref{tab:sources}). Pictures that fit
inside $320\times240$ pixels are marked \texttt{small} (1,624 of the illusions); they stay in the index but were
not categorised.

\section{Categories}\label{sec:categories}

\subsection{Scheme}

The illusions were divided by \emph{what changes in what one sees}, a choice that avoids committing to a mechanism.
The categories were set by comparing the schemes of several expert collections (Table~\ref{tab:cats}). A picture can
have several categories and has one main category; the code T marks an illusion that is also trick art, and ? a
picture whose category the judge could not tell. A mechanism axis (low-level or high-level, for example) was left
out, because most mechanisms are still hypotheses.

\begin{table}[t]
\centering
\small
\caption{Categories of the 11,421 categorised illusions. \emph{Main}: pictures with this main category. \emph{Any}:
pictures with this category among their categories. \emph{Check}: of the pictures in the human check with this main
category, how many had it among the human categories.}
\label{tab:cats}
\begin{tabular}{llrrr}
\toprule
code & category (examples) & main & any & check \\
\midrule
M & motion (peripheral drift, Ouchi, apparent motion) & 4,026 & 4,567 & 24/30 \\
G & geometric (Müller-Lyer, Ebbinghaus, café wall, Ponzo) & 2,667 & 3,199 & 16/30 \\
C & colour (colour contrast, assimilation, watercolour) & 1,416 & 1,930 & 21/30 \\
L & lightness and contrast (Hermann grid, White, checker shadow) & 945 & 1,332 & 13/30 \\
I & impossible figures (Penrose triangle) & 587 & 602 & 26/30 \\
D & depth and 3-D shape (shape from shading, hollow mask) & 547 & 748 & 4/30 \\
A & ambiguous figures (Necker cube, Rubin's vase) & 400 & 475 & 16/30 \\
F & face and object recognition (Thatcher illusion) & 224 & 306 & 18/30 \\
R & afterimage, adaptation and fading (lilac chaser, Troxler) & 218 & 263 & 8/30 \\
K & completion and illusory contours (Kanizsa triangle) & 200 & 347 & 12/30 \\
X & multimodal (rubber hand, size--weight) & 16 & 16 & 13/21 \\
? & unclear & 173 & 173 & 1/30 \\
T & also trick art (with another category) & --- & 155 & --- \\
\bottomrule
\end{tabular}
\end{table}

\subsection{Procedure}

The pictures labelled illusion that are not small and are the representative of their work (11,421) were
categorised by sub-agents of Claude Opus 5.5 from the image alone, on sheets of six tiles, with the definitions of
Table~\ref{tab:cats} and typical examples of each category (model \texttt{tax-blind-1}). The sub-agents also gave the
name of the illusion when they recognised it (7,507 pictures). After the human check, the rule for D was narrowed:
D is used only when the perceived depth or 3-D shape itself changes; when the result is that size or shape looks
different, the picture is G, and when depth keeps flipping, it is A. The 2,015 pictures with D, R or X were
categorised again under this rule (\texttt{tax-blind-2}), which reduced D from 1,696 to 740 pictures (of all
categorised pictures, at that time 13,680). At the same time, hands-on demonstrations and photographs of
experiments were tagged \texttt{demo} (221 pictures). Most pictures have one category (8,813) or two (2,532); the
mean is 1.24.

\subsection{Blind human check}

Before the second round, 30 pictures were drawn at random from each main category (all 21 of X), 351 in all. The
author gave each one or more categories, or ``not an illusion'', without seeing the model's categories or the
source. Table~\ref{tab:cats} (column \emph{check}) shows how often the human categories contained the model's main
category: most often for impossible figures (87\%) and motion (80\%), least often for afterimages (27\%) and depth
(13\%). Over all 351, the figure is 49\% (172/351; 174 with the final categories). The rater gave 1.08 categories per
picture, the model 1.33. Three differences stand out:
\begin{enumerate}
\item Many of Kitaoka's geometric or lightness figures appear to move to a human observer; the rater gave them M,
      while the model, which sees a still image, did not.
\item The model gave D where the rater named the effect of the depth cue: size (G) or flipping depth (A). This
      led to the narrower rule for D.
\item Demonstrations that ask the viewer to stare or to take part (afterimage demos, photographs of touch
      experiments) were often called ``not an illusion'' by the rater (33 pictures in all).
\end{enumerate}

\subsection{Links to illusion concepts}

We built a list of 353 illusion concepts from Wikidata \citep{vrandecic2014}: the items under \emph{optical
illusion} (Q174923) in its class tree, the articles in the English Wikipedia's \emph{List of optical illusions}, and
items found through illusion categories in several Wikipedias, minus a hand-made list of non-illusions such as
special effects. For each we give the English and Japanese names and descriptions, and the discoverer and year where
Wikidata gives them. The 175 concepts from the class tree or the list, or listed in at least three languages, are
marked \texttt{core}; the others include films, magic tricks and places. Records were linked to concepts through the
Commons category of the file, the image of the Wikidata item or the list, names of core concepts in titles, and
from a linked image to images that look the same (perceptual-hash matches): 14,198 links for 13,028 records. The
table gives the method of each link.

\section{Licences and the image release}\label{sec:licences}

\subsection{Licence classes}

The stated licences were normalised and put in three classes: \emph{free} (public domain, CC0, CC BY, CC BY-SA, Free
Art Licence), \emph{nc} (Creative Commons with NonCommercial and/or NoDerivatives terms) and \emph{none} (all rights
reserved, no statement, unknown, or a licence we do not redistribute under, such as GPL or GFDL). A source's own
restriction (Kitaoka and Bach ask that images not be redistributed) puts all its records in \emph{none}. Of the
60,362 records, 13,308 are free, 7,915 nc and 39,139 none. Of the 11,421 categorised illusions, 1,302 have at least
one free record and 533 an nc record; the other 9,586 can only be given as links.

\subsection{Repost screen}

A licence stated by an uploader is only valid if the uploader is the author. Illusion images are often reposted
under licences their authors never gave, so we bundled a licensed file only if all of the following held:
\begin{enumerate}
\item It is not labelled \texttt{not\_illusion}. These pictures, mostly photographs, are given as links only, which
      also keeps the release small.
\item The same picture or work is not also published by a source that forbids redistribution, unless the licensed
      copy comes from the author's own release (Visiome, the Journal of Illusion, Gutenberg).
\item Its dHash and aHash are not both within 10 bits of a file from a source that forbids redistribution.
\item It is not a Flickr upload of an illusion, trick or unsure picture (Flickr uploaders are often not the
      authors).
\item On Commons, it is marked as the uploader's own work or as public domain.
\item Its metadata names no artist whose illusion works are protected.
\item It passed a visual check.
\end{enumerate}
For the visual check, the 2,816 illusion, trick and unsure pictures that passed rules 1--6 were shown to model
sub-agents on sheets of six tiles, each with the source records (site, title, author, credit, licence). The
sub-agents were told to exclude when in doubt, in particular known artists' works, scans and screenshots of books or
screens, photographs of modern murals, street paintings or museum exhibits, foreign watermarks and logos, collages,
and tiles they could not see. Tiles that had rendered black (transparent images) were rendered again on white and
judged a second time. Finally, pictures kept only because the uploader seemed to be the artist were excluded unless
the Commons record holds a permission ticket of the Wikimedia volunteer response team. The check kept 2,449 pictures
and excluded 367.

\subsection{Image release}

The bundled files are given in two zip archives with one folder per label and the files named by their SHA-256:
\texttt{images-free.zip} (2,163 files, 7.4~GB: illusion 634, trick 1,366, unsure 163) and \texttt{images-nc.zip}
(366 files, 0.18~GB: illusion 334, trick 4, unsure 28). Each holds \texttt{ATTRIBUTION.csv} with the source page,
author and licence of every file; each file keeps its own licence. Every file that has a free or nc licence but was
not bundled is listed in \texttt{files.csv} with the reason.

\section{Tables}\label{sec:tables}

The index is a set of CSV files (Table~\ref{tab:tables}). Joins use the picture id and the file SHA-256. Descriptions
written by the sources are not included because they are copyrighted text; the page URL leads to them.

\begin{table}[t]
\centering
\small
\caption{Tables of the index.}
\label{tab:tables}
\begin{tabularx}{\textwidth}{lrX}
\toprule
file & rows & content \\
\midrule
\texttt{pictures.csv} & 47,413 & label, round and note; small; work and representative; categories, main category,
  illusion name; demo; sources; zip; \texttt{no\_ai\_input}; flags \\
\texttt{records.csv} & 60,362 & source, page and file URL, file SHA-256, picture, title, author, credit, date, stated
  and normalised licence, licence class \\
\texttt{files.csv} & 55,468 & SHA-256, picture, format, size, frames, dHash, aHash, zip, reason for not bundling \\
\texttt{concepts.csv} & 353 & Wikidata illusion concepts: names, descriptions, discoverer, year, core \\
\texttt{record\_concepts.csv} & 14,198 & record--concept links with the method \\
\texttt{check\_labels.csv} & 300 & blind human check of labels: sample stratum, first-round and final model label,
  human label \\
\texttt{check\_categories.csv} & 351 & blind human check of categories: model main and categories, human
  categories \\
\texttt{repost\_check.csv} & 2,816 & visual repost check: keep or exclude, reason \\
\texttt{categories.csv} & 12 & category codes with English and Japanese names \\
\bottomrule
\end{tabularx}
\end{table}

\section{Limitations}\label{sec:limits}

\begin{itemize}
\item \textbf{The labels are a model's.} They were made from the image alone and agree with one human rater on
  two thirds of a hard sample. They are a starting point for selection, not ground truth. The human checks come
  from a single rater, the author, so the agreement figures do not measure agreement between people.
\item \textbf{Motion in still images.} The model does not experience illusory motion in a still image, so motion
  illusions in Kitaoka-style figures are likely under-labelled as M and may be labelled as geometric or lightness
  illusions instead.
\item \textbf{Coverage.} The index covers the chosen sources as they were in October 2026. It is dominated by
  Kitaoka's pages, so his kinds of illusion, especially motion and colour, are over-represented compared with other
  collections. Videos are not included.
\item \textbf{Grouping.} Works were grouped only within a source page; variants spread over different pages or
  sources are grouped only when they are the same image at another size.
\item \textbf{Licences.} The licences are those stated by the sources. The repost screen is strict, but it cannot
  prove authorship; if a bundled file should not be there, we ask users to report it so that it can be removed in a
  new version.
\item \textbf{Use of the images.} Most images are available only from their sources, under their terms. For the
  pictures flagged \texttt{no\_ai\_input}, the content signal of the source applies.
\end{itemize}

\section*{Data and code availability}

The tables, the crawler and the screening tools are at \url{https://github.com/eijwat/illusion-image-index}. The
archived release with the image zips is on Zenodo, \href{https://doi.org/10.5281/zenodo.24520368}{doi:10.5281/zenodo.24520368}. Code is under the MIT licence, the tables, labels
and categories under CC BY 4.0, and every bundled image under its own licence as listed in \texttt{ATTRIBUTION.csv}.

\section*{Acknowledgements}

This work was supported by the Ministry of Education, Culture, Sports, Science and Technology (MEXT), Japan, through
SPReAD (Supporting Pioneering Research through AI for 1,000 Discovery challenges).

The analysis code, the analyses and drafts of this manuscript were prepared with the help of AI assistants
(Anthropic Claude Code) under the direction of the researcher. The author is responsible for the content.

\bibliographystyle{unsrtnat}
\bibliography{refs}

\end{document}